\documentclass[cameraready]{Interspeech27}
\usepackage{comment}
\usepackage{hyperref}

\title{SyDH: An Audiovisual Speech Corpus of Audio-Driven Digital Humans}

\author[
affiliation={1},
]
{Dinh Nam}
{Pham}
\author[
affiliation={1},
]
{Alexander}
{Wißmann}
\author[
affiliation={2},
]
{Jasmin}
{Riegel}
\author[
affiliation={2},
]
{Tobias}
{Reichenbach}
\author[
affiliation={1},
]
{Dorothea}
{Kolossa}

\address{
    $^1$ Technical University of Berlin, Berlin, Germany \\
    $^2$ Friedrich-Alexander University of Erlangen–Nuremberg, Erlangen, Germany
}

\email{dinh-nam.pham@campus.tu-berlin.de, alexander.wissmann@tu-berlin.de}


\usepackage{csquotes}

\begin{document}
\maketitle

\begin{abstract}
Virtual humans are increasingly deployed across different platforms in several domains, yet little is known about how they influence the perception of audiovisual speech. We introduce SyDH, a large-scale corpus of audio-driven digital humans designed to address this gap. Our pipeline follows industry-standard workflows for 3D character creation, using Character Creator, facial animation with NVIDIA's Audio2Face, and real-time rendering in Unity, ensuring compatibility with practical deployment scenarios. The corpus comprises 27,200 video clips (\SI{22.6}+ hours) from \SI{12} digital humans, with a subset varying lighting, expressiveness, facial symmetry, and temporal smoothing. Quality metrics confirm high fidelity, and automatic audiovisual speech recognition experiments demonstrate audiovisual benefit under noise. SyDH enables researchers to investigate how talking digital humans shape human perception and communication, informing the design of more effective and naturalistic virtual avatars across multimedia applications. The complete Unity project and the SyDH corpus are released for non-commercial use.
\end{abstract}

\section{Introduction}\label{sec_intro}

Virtual avatars, digital representations of users, have gained traction in recent years, being increasingly used in gaming, movies, education, healthcare, XR, as well as customer service. The arguably most prominent type of such avatars are virtual humans, modeling human appearance and behavior, including speech, which serves as a primary modality for interaction with virtual humans. Notably, the field of audio-driven facial animation has made significant advances in synthesizing facial movements corresponding to a given speech signal, resulting in talking head (TH) videos \cite{Jiang2024Audiodriven}, which show the speaker's head and shoulders. 

Current works on TH synthesis focus mainly on visual appeal, naturalness, synchronization, and similarity to a given reference \cite{Trioux2025SubjectiveFidelityAssessment,Zhou2024Subjectiveandobjective,meng2024comprehensivetaxonomyanalysistalking,quignon2025thevalevaluationframeworktalking}, achieving remarkable visual fidelity. Since aesthetics are typically prioritized, functional aspects of audio-driven THs, such as improving speech comprehension, are often overlooked.

While listeners mostly rely on auditory information under optimal conditions, the visual modality becomes a critical supplementary channel when the audio is degraded (e.g., background noise or competing talkers), thereby making speech comprehension inherently multi-sensory. The resulting improvement in intelligibility, known as audiovisual (AV) gain, is essential for communication in difficult conditions \cite{Sumby1954-qr,PEELLE2015169}.
However, the speaker's face is inaccessible in audio-only communication (e.g. telephone communication or voice-notes) and media (e.g. podcasts or audiobooks) as well as in low-bandwidth streaming. Facial masks can also cover the speaker’s face, restricting the information available. In such scenarios, audio-driven synthetic THs could provide essential cues to restore visual speech, potentially improving intelligibility \cite{VARANO2026121654}.

Since the benefits of synthetic TH videos for human speech perception remain underexplored, we introduce SyDH (Synthetic Digital Humans), an audiovisual corpus of 27,200 audio-driven TH video clips, totaling \SI{22.6}+ hours of audiovisual speech, featuring \SI{12} digital humans, designed to study their effect on human speech perception. To support more nuanced investigations, a subset of the corpus introduces controlled variations in lighting, as well as facial animations modified to create differences in expressiveness, symmetry, and temporal smoothing.

Unlike approaches that synthesize 2D TH videos of real speakers, our work utilizes 3D digital humans.
We define a digital human as a production-ready 3D model that has undergone rigorous retopology (optimizing mesh geometry for deformation) and rigging (adding a skeletal structure), both of which enable extensive parametric control within a 3D pipeline.
This inherent structure distinguishes our assets from unstructured representations such as diffusion-based videos or raw 3D scans, and supports editing as well as standardization, which allows for integration into complex environments, such as game engines. Such environments also allow for further control of the output TH and all aspects of its rendering, while remaining computationally efficient. Additionally, virtual humans included in SyDH can be seamlessly included in existing 3D pipelines.


In addition to the synthesis of visual stimuli to improve speech intelligibility, our corpus, SyDH, is a versatile resource for a wide range of research topics, such as speech perception, human-computer interaction, quality assessment, and affective computing.
Finally, SyDH provides a foundation for multidisciplinary research, studying both the implications of talking virtual humans on communication in general, and the technical aspects of their synthesis.
We release the Unity project at \url{https://github.com/mtec-TUB/SyDH} alongside a link to download the video corpus, providing all models, scripts, and assets. Beyond reproduction, this allows others to expand the pipeline by introducing new characters and drive THs from any compatible facial animation source. Additionally, it allows others to exercise control over essential settings such as illumination, camera perspectives, and animation post-processing.

\section{Related Works}\label{sec_related_works}
Significant progress has been made in audio-driven facial animation, which can be categorized into (i) 2D TH synthesis that produces 2D videos, and (ii) 3D facial animation models, which yield facial motion representations (e.g., parametric coefficients, blendshape weights, or mesh sequences).

Although 2D methods, which typically rely on pixel-based generative models \cite{meng2024comprehensivetaxonomyanalysistalking}, achieve high visual fidelity, they lack the structural representations required for editing or integration into 3D environments. In contrast, 3D approaches provide motion representations that can drive digital humans, offering editability and portability \cite{Pan2025vasarig,audio2face}.
However, many of those approaches rely on unstructured rendering techniques such as NeRF or Gaussian splatting \cite{meng2024comprehensivetaxonomyanalysistalking}, which are computationally demanding and less compatible with standard production pipelines.

Thus, we utilize an audio-driven 3D TH model to animate digital humans within a 3D engine. This takes advantage of the high-fidelity facial animations achieved by 3D TH models while aligning with common use cases, where digital humans are animated and rendered in 3D engines such as Unreal Engine and Unity. 

Previous research indicates that virtual humans provide benefits for speech-in-noise comprehension. \cite{Devesse2018-as} showed that characters created with MakeHuman \cite{Makehuman} and rendered in Unity can improve speech intelligibility by \SI{1.5}{dB} to \SI{2.0}{dB}, while \cite{Cooper2025} confirmed a significant AV gain for virtual humans rendered in Unity in behavioral scores as well as in neural tracking. 

However, earlier studies are limited in scale, diversity, and reproducibility, as they rely on low-fidelity 3D models, small sentence sets, single avatars, or closed-source lip animation tools. SyDH addresses these limitations by providing a large-scale, controllable, and reproducible dataset with industry-standard digital humans.

Existing datasets, by contrast, are built either to train TH models (e.g., VOCA \cite{voca}, MEAD \cite{MEAD}) or to evaluate visual quality (e.g., THQA \cite{thqa}), and typically feature real people rather than digital humans. Although there are datasets for digital humans, such as DDH-QA \cite{ddh-qa}, these focus on body action or motion distortions and compression artifacts, rather than facial animation for speech. Furthermore, while the AMIS dataset \cite{amis} features 3D characters from Reallusion Character Creator, its animations are extracted from RGB-D camera data rather than audio-driven generation. Addressing the gap of virtual-human-based TH datasets, SyDH is the first public dataset featuring audio-driven digital humans that are suitable for speech recognition and perception research. 

\section{Talking Head Synthesis Pipeline}\label{sec_pipeline}

In the following, we describe our pipeline to create SyDH.

\subsection{Digital Human} \label{subsec_dig_hum}
Aiming to align with industry standards and common real-world uses, we decided to use modern high-quality 3D digital human models. For this purpose, we created digital humans using Reallusion Character Creator (CC) 4\footnote{\url{https://www.reallusion.com/character-creator/} (accessed 1. April 2026)}, customizing facial appearance, skin, hair, eyes, and clothing starting from CC3+ and CC4 base models.

\subsection{Facial Animation} \label{subsec_animation}
A key benefit of characters constructed with CC is the ability to control their facial movement using ARKit blendshapes\footnote{\url{https://developer.apple.com/documentation/arkit/arfaceanchor/blendshapes/}(accessed 1. April 2026)}, which are a set of \SI{52} coefficients, each representing a facial feature, such as lip pucker, or jaw drop. This coefficient ranges from \SI{0.0} (neutral) to \SI{1.0}, allowing fine-grained control to achieve various facial expressions.


Nvidia's Audio2Face (A2F) \cite{audio2face}, specifically the \enquote{Mark} model (version 2023.2.0) in Nvidia's Omniverse\footnote{\url{https://www.nvidia.com/en-us/omniverse/}(accessed 1. April 2026)} A2F app is used to synthesize the corresponding ARKit blendshapes for each frame.
As recommended by A2F, speech is downsampled to \SI{16}{kHz} and the target frame rate of the blendshapes is set to \SI{60}{fps}. Automatic emotion detection is turned on, helping to achieve more natural expressions.

Since the subsequent pipeline, that is, the rendering of the blendshapes in Unity (section \ref{subsec_rendering}), requires only ARKit coefficients, but A2F outputs a Universal Scene Description (USD), a custom script extracts frame-by-frame blendshape weights. Finally, blendshapes for each frame are stored in a JSON file, ready to be imported to Unity.

Reliance on well-established tools, including CC, ARKit, Unity, and A2F, which are used for games (e.g., Unawake, Fort Solis, Stalker 2), and interactive avatars (e.g., Dell Technologies, Hippocratic AI, Aww Inc.), lets us create a pipeline in line with the industry standard.


\subsection{Rendering} \label{subsec_rendering}
Using Reallusion's Auto Setup Tool\footnote{\url{https://www.reallusion.com/auto-setup/unity/default.html} (accessed 1. April 2026)}, a digital human, that is, a CC character (section \ref{subsec_dig_hum}), is imported into Unity\footnote{\url{https://unity.com} (accessed 1. April 2026)} and the virtual camera is positioned at eye level (X=0, Y=1.65, Z=0.42) with an \SI{82}{\degree} horizontal field of view. Depending on a character's height, the camera is adjusted in the Y-axis.

To enhance visual clarity, temporal anti-aliasing with a sharpening strength of \SI{2.0} is applied. Additionally, we add a subtle idle animation of gentle breathing and upper-body sway from the Virtual Human Project (VHP) toolkit \cite{VHP} to avoid the unnatural look of a fully static character.

A custom C\# script drives the facial animation by assigning blendshape values to the character's morph targets frame-wise at \SI{60}{fps}, matching our prior A2F settings. Because naming conventions differ between the ARKit blendshapes and the character rig's morph targets, the script uses a custom dictionary for mapping (e.g., mapping \texttt{jawOpen} to \texttt{Merged\_Open\_Mouth}).
Finally, to overcome Unity's initialization overhead, a \SI{0.2}{s} pre-roll delay is added, which prevents the audio from starting before the animation begins. 


\subsection{Animation Parameters}\label{subsec_params}
Effectively augmenting speech with visual cues in the form of TH animations requires them to be accurate, on the one hand, and acceptable to users \cite{Wilczkowia2024} on the other. 

Thus, we introduce parameters to evaluate possible influences on the perception of TH animations, namely expressiveness, symmetry, and temporal smoothing. For this purpose, the following transformations are applied to the blendshape coefficients for each frame $i$:

\subsubsection{Expressiveness}
Varying the expressiveness of the animation is achieved through amplitude scaling of the blendshape coefficients, i.e., scaling the intensity of facial movements.
Given a coefficient $v_i \in [0.0,1.0]$ and the scaling factor $k \geq0$, the modified value is
$v_{i}^{\prime}= \text{min}\{v_{i} \cdot k, 1.0 \}$.
This allows for the study of how exaggerated or reduced mouth movements influence communication with avatars. To avoid uncanny artifacts, we exclude the eyes and brows from this transformation.

\subsubsection{Symmetry}
Some blendshapes occur in bilateral pairs, such as \texttt{Mouth\_Smile\_L} and \texttt{Mouth\_Smile\_R}, allowing for asymmetric facial movements.

To control symmetry, we define a parameter $d\in[0,1]$.
For each bilateral pair $\{a_i,b_i\}$, we calculate the mean $c_i = (a_i+b_i)/2$, which corresponds to perfect symmetry. The modified coefficients, $\{a_i^{\prime},b_i^{\prime}\}$, are calculated by linear interpolation: $a_i^{\prime} = \text{lerp}(a_i, c_i, d)$ and $b_i^{\prime} = \text{lerp}(b_i, c_i, d)$, with 
\begin{equation}
    \text{lerp}(x, g, \lambda) = x+(g-x)\cdot \lambda.
\end{equation}

Adjusting $d$ corresponds to shifting the original blendshape coefficients ($d=0$, with the observed degree of asymmetry) towards perfect symmetry ($d=1$).

\subsubsection{Temporal Smoothing}
To mitigate rapid fluctuations, an exponential moving average is applied to each blendshape coefficient $w_i$ at frame $i$.

Smoothing is implemented through $w^{\prime}_i = \text{lerp}(w^{\prime}_{i-1}, w_i, 1 - s)$, with $s\in[0,1]$ as a smoothing factor.

Although temporal smoothing reduces jitter, too much smoothing results in an unresponsive animation. Thus, a balanced smoothing factor is the target.

\subsection{Summary of Talking Head Synthesis}\label{subsec_summ_th_synth}
With the design specified above, our synthesis pipeline follows a standard digital human workflow, incorporating common tools and methods for 3D assets, animation data, rendering, and animation post-processing. This setup ensures high compatibility with existing 3D pipelines and supports deployment across visual media, mobile apps, video games, and virtual environments.

\begin{figure}[htb]
    \centering
    \includegraphics[width=\columnwidth]{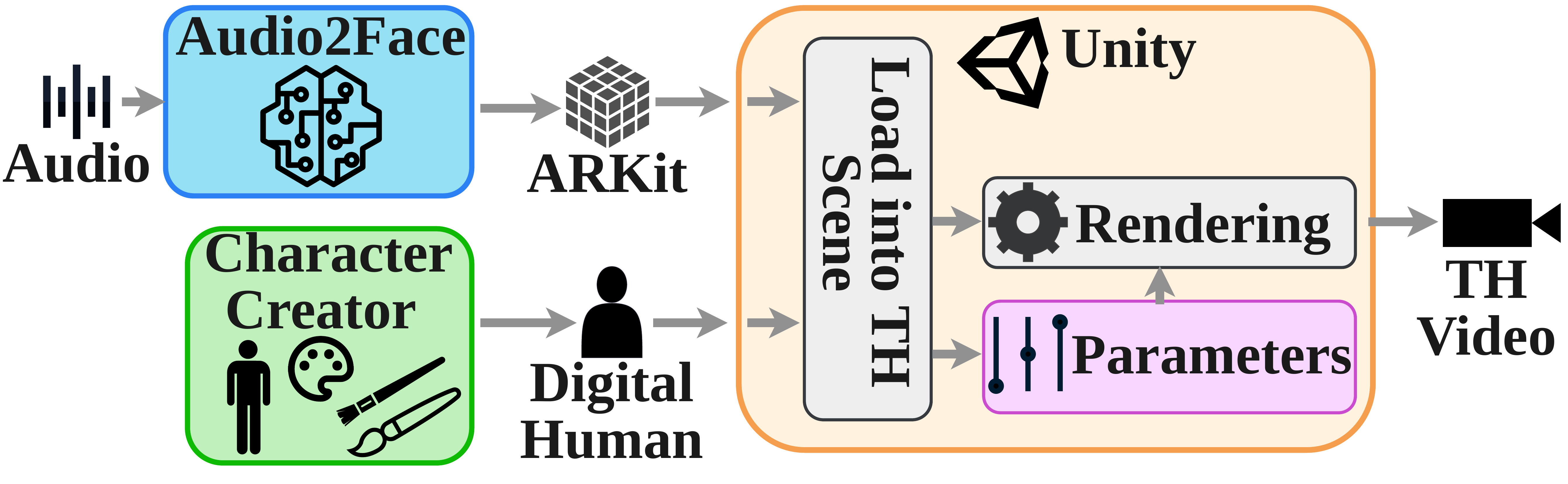}
    
    \caption{Overview of the pipeline for SyDH.}
    \label{fig:pipeline}
\end{figure}

Notably, the pipeline can operate in real-time as A2F supports real-time streaming \cite{audio2face} and our script is designed for real-time rendering. Moreover, this setup requires less computational effort compared to neural rendering approaches. All parts of the pipeline can be used freely, with the exception of CC, which is a licensed tool. However, by using the CC characters already available in the SyDH project, free reproduction is possible without relying on commercial software. An overview of the pipeline is shown in Figure \ref{fig:pipeline}.

\section{Dataset Design}\label{sec_dataset_design}
\label{sec:dataset-design}
Our pipeline offers fine-grained control over all aspects of the TH video synthesis, allowing for application-specific optimizations. While developers traditionally select animation parameters based on visual appeal or intuitive preference, we adopt speech intelligibility (SI), approximated by audiovisual speech recognition (AVSR) performance, as our primary optimization target.

\subsection{Ablation Study} \label{subsec_ablation}
\begin{figure}[htb]
  \setlength{\tabcolsep}{1pt}
  \renewcommand{\arraystretch}{0.7}
  \begin{tabular}{cc}
    \includegraphics[width=0.495\linewidth]{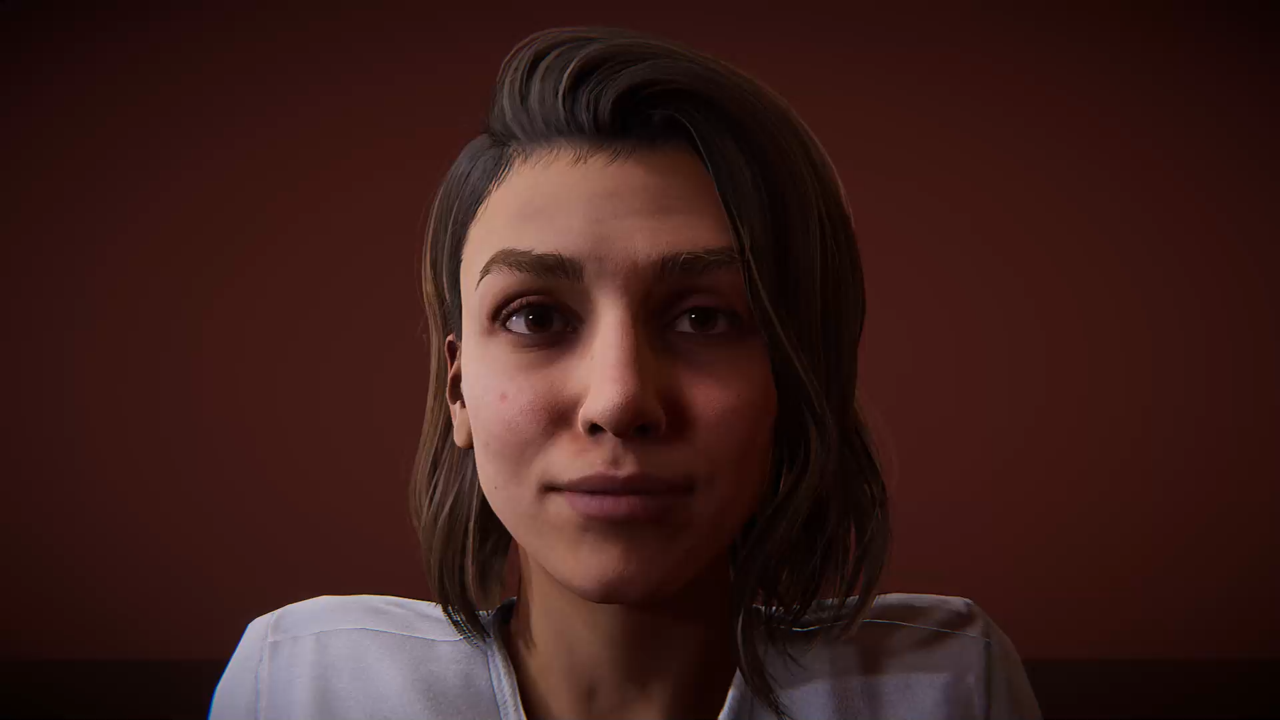} &
    \includegraphics[width=0.495\linewidth]{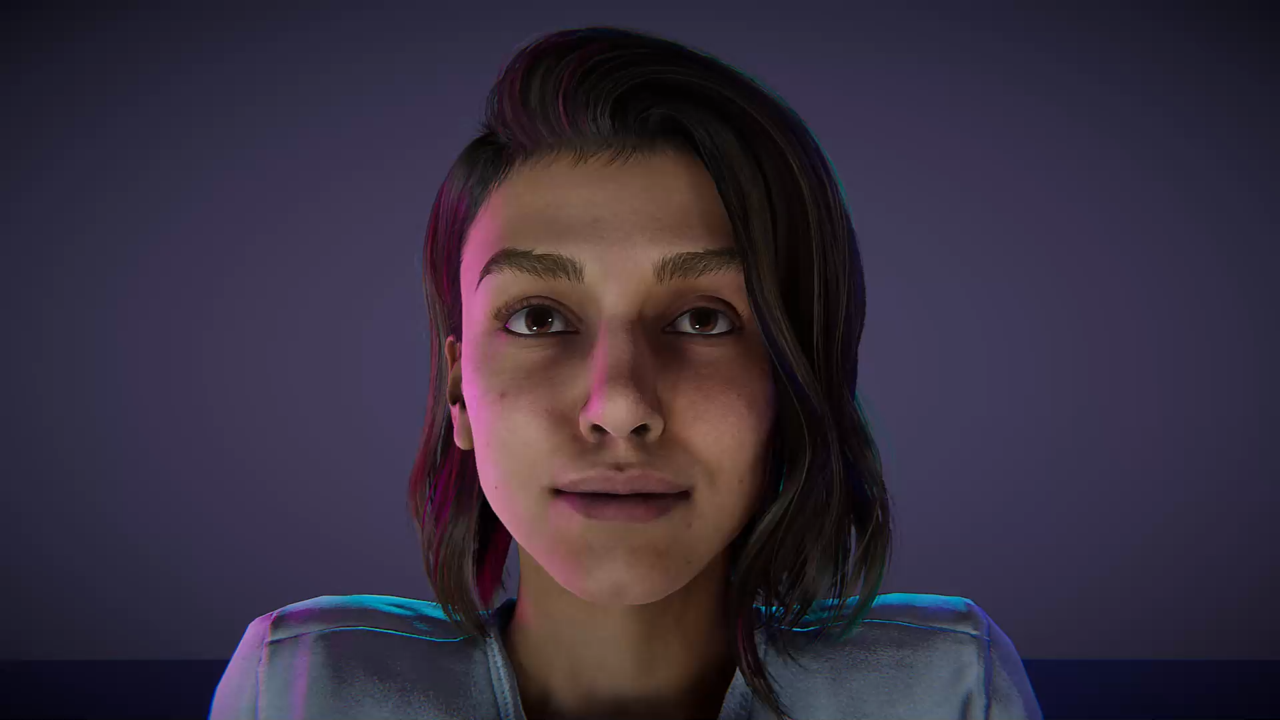} \\
    (A) Shady & (B) Neon\\[4pt]
    \includegraphics[width=0.495\linewidth]{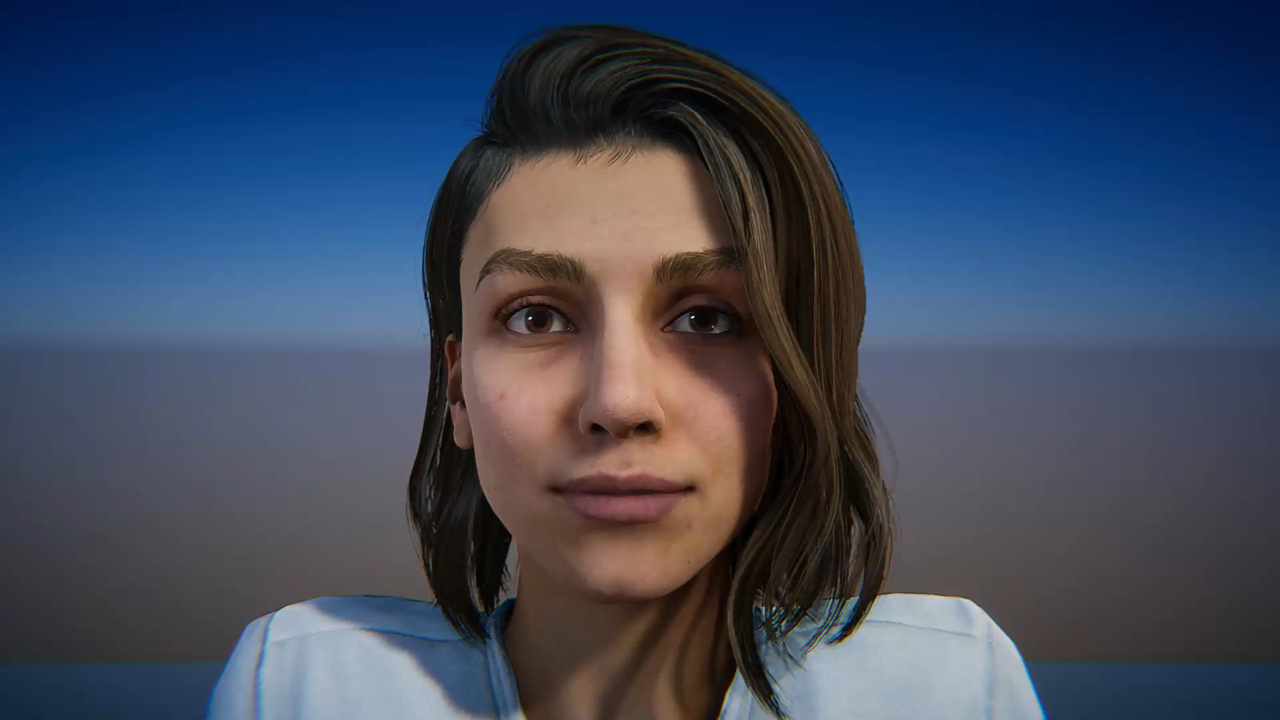} &
    \includegraphics[width=0.495\linewidth]{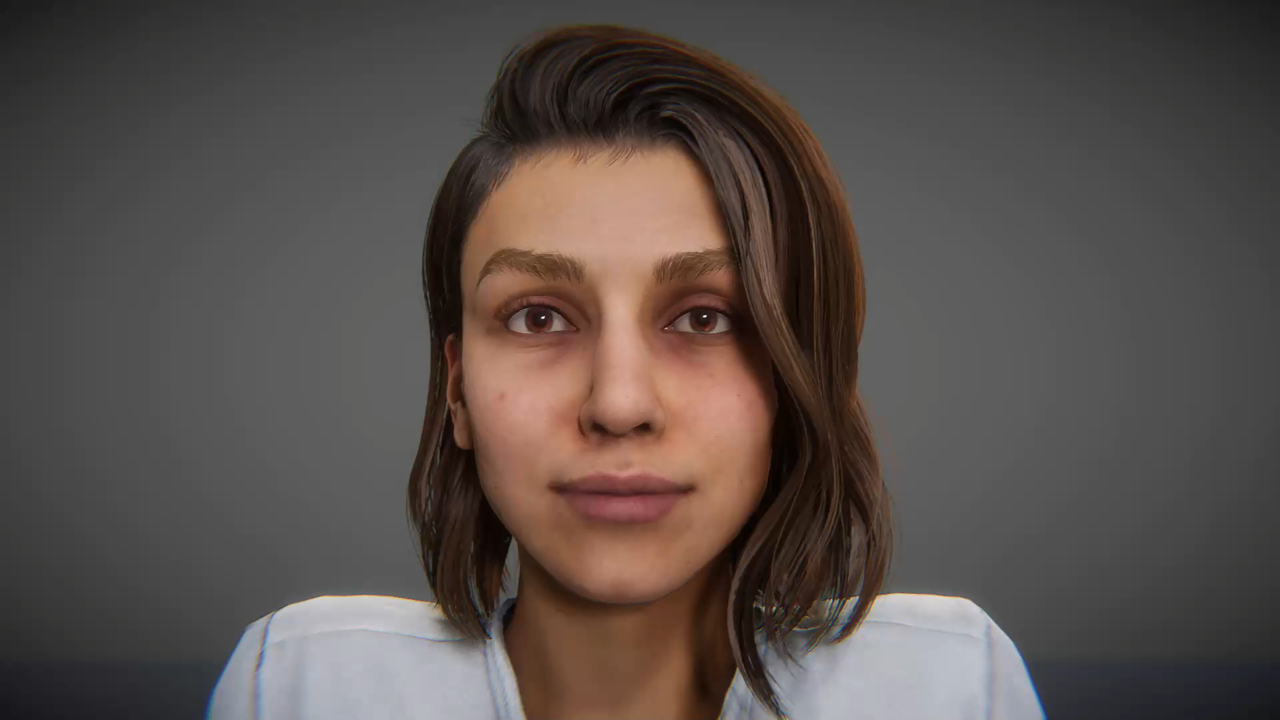} \\
    (C) Sunny & (D) Well-illuminated 
  \end{tabular}
  \caption{A talking head of SyDH with different lighting presets.}
  \label{fig:lighting}

    \vspace{-3mm}
\end{figure}

We therefore find specific animation parameters through an ablation study that aims to maximize the AV gain exhibited by AVSR. Practically, this means finding the optimal choice for the three animation parameters, expressiveness, symmetry, temporal smoothing, and the environmental parameter, lighting.
For each of them, we define a discrete set of values to evaluate:
\begin{enumerate}
\item \textbf{Lighting:} As shadows and light affect not only the visual clarity of the mouth but also the perceived naturalness, lighting might have an impact on visual cues and is therefore considered as a parameter. Four presets from the Reallusion Auto Setup tool for Unity are used, which we refer to as: \textit{shady}, \textit{neon}, \textit{sunny}, and \textit{well-illuminated} (see Fig.~\ref{fig:lighting}).
\item \textbf{Expressiveness (k):} The expression intensity is evaluated in the range from \SI{0.0} (static) to \SI{2.0} in increments of \SI{0.25}..
\item \textbf{Symmetry (d):} The original asymmetric A2F output ($d=0$) is compared with perfectly symmetric animations ($d=1$).
\item \textbf{Smoothing (s):} An exponential moving average is applied with smoothing factors of \SI{0.0} (none), \SI{0.3}, \SI{0.6}, and \SI{0.9}..
\end{enumerate}


Considering the evaluation cost per parameter configuration, exhaustive search for the best configuration becomes unfeasible. Thus, a greedy sequential optimization strategy is adopted. Starting from a baseline configuration ($k=1.0$, $d=0.0$, $s=0.0$), we first varied the lighting while keeping all other parameters constant. With the optimal lighting level set, expressiveness, symmetry, and temporal smoothing are subsequently evaluated (see Section \ref{subsec_exp_setup}), each time locking in the best-performing parameter choice.
This cascading design ensures that each parameter's contribution is individually evaluated and that the search space is feasible.

\subsection{Source Data} \label{subsec_source_data}
To isolate the influence of the synthetic THs under investigation, the well-researched GRID corpus \cite{Cooke2006-bg} is chosen as a source of speech data. \SI{34} speakers, each providing \SI{1000} utterances of three-second length alongside natural TH videos are included in the dataset. The utterances follow a fixed grammar with a semantically unpredictable sentence structure, making it a standard benchmark for evaluating intelligibility.

Although in-the-wild datasets, such as LRS3 \cite{Afouras2018LRS3TEDAL} offer greater linguistic diversity, GRID was deliberately chosen to eliminate potential confounder variables. Its controlled sentence structure and standardized recording environment eliminate confounding factors, including word context, sentence length, vocabulary, background environment, lighting, and pose, thereby enabling a fair comparison across experimental conditions. Through the large number of samples per speaker, GRID additionally allows for speaker-specific experiments.

\begin{figure}[hb]
    \centering
    \includegraphics[width=\columnwidth]{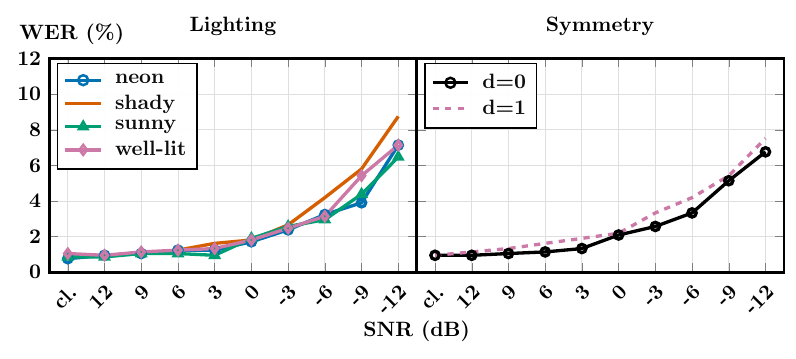}
    \vspace{-4mm}
    
    \caption{Test performance of fine-tuned AVSR models as a function of lighting and symmetry, evaluated at SNRs between \SI{-12} and \SI{12}{dB} and for clean (cl.) audio.}
    \label{fig:ablation}
    
\end{figure}

\subsection{Experimental Setup}\label{subsec_exp_setup}

TH synthesis parameters are optimized for audiovisual speech recognition performance, which we employ as a computational proxy for audiovisual speech intelligibility.

For this purpose, we employ AV-HuBERT~\cite{avhubert}, a large-scale AVSR model, pre-trained on \SI{1,759}{hours} of data and fine-tuned by Anwar et al. ~\cite{muavic} on the MuAViC corpus.
This model has been shown to exhibit human-like audiovisual perception, including the McGurk effect~\cite{grasse2025artificialneuralnetworkstrained,Ma2025.08.20.671347}.

With this model setup as an estimator of SI, a dedicated subset is generated for each investigated parameter configuration, using the same four digital humans, each paired with the audio of a speaker from the GRID corpus (\ref{subsec_source_data}) of corresponding gender, selecting speakers 4, 5, 6, and 7. For each speaker, \SI{300} sentences are selected randomly, but using the same sentences in each subset. For these sentences, TH videos are produced, resulting in \SI{1,200} unique TH samples per subset (totaling one hour). Thus, all subsets are identical in every aspect, including source speech material, speaker identities, digital humans, and environment, with the setting under investigation being the only independent variable.
For each setting, the corresponding subset is split identically into training, validation and test set with a ratio of \SI{70}:\SI{15}:\SI{15}, respectively. 


To bridge the gap between AV-HuBERT's training distribution and the characteristics of the THs, an independent instance of the model is fine-tuned for each setting using the training set of the corresponding subset.

To generalize the model to acoustic degradation, babble noise is added during training and evaluation by mixing three random samples from the speech subset (\SI{20,35}{hours}) of the MUSAN corpus \cite{musan2015}.
For each training epoch, each sample is augmented with a new noise mixture with a Signal-to-Noise Ratio (SNR) randomly sampled from $\{9,6,3,0,-3,\dots,-9\}$ dB.
AV-HuBERT's \cite{avhubert} preprocessing was adopted, including cropping the mouth region, converting to grayscale, and downsampling to \SI{25}{fps}.
All hyperparameters and training settings were also adopted from \cite{avhubert}, while fine-tuning uses autoregressive cross-entropy loss with AdamW \cite{LoshchilovH19} at a learning rate of $10^{-4}$, with weight decay \SI{0.01} and a warmup ratio of \SI{0.08}.. We train for \SI{50}{epochs} using early stopping with a patience of 5, evaluated by the Word Error Rate (WER) of the validation subset at \SI{-9}{dB}.

This SNR, \SI{-9}{dB}, approximates the SRT50 of the GRID corpus \cite{Varano2021-qa, barker_2007_grid_si}, that is, the SNR where human listeners correctly understand \SI{50}{\percent} of the words. Around this SNR, the contribution of visual cues is maximal \cite{Yuan2021-db,Crosse2016-sx,Cooper2025}. Fixing the validation SNR ensures that performance differences reflect the contribution of visual cues rather than fluctuations in noise level.
After fine-tuning, the TH videos are evaluated on the test set with babble noise at nine SNR levels, $\{12,9,6,\dots, -12\}$~dB. 



\subsection{Findings}\label{subsec_findings}
The results for lighting and symmetry are illustrated in Figure \ref{fig:ablation}, while the average WER for expressiveness and smoothing is reported in Tables \ref{table_expressiveness} and \ref{table_smoothness}. We perform statistical testing by computing confidence intervals with a confidence level of \SI{95}\% for all WERs, using an implementation \cite{Ogun2023} of \cite{Bisani2004CI}. 
The WER increases with decreasing SNR, while presumably strengthening the reliance on the visual modality. Hence, the most significant differences in WER can be observed at the most adverse SNRs of \SI{-9} and \SI{-12}{dB}. 

\subsubsection{Lighting}
\textit{Shady} lighting clearly performed worst, most likely due to shadows partially obstructing vision of the mouth.
The other lighting conditions show marginal, non-significant WER differences.
Marginal differences between lighting conditions might be explained by: (i) the mouth cropping and grayscale conversion required for AV-HuBERT, which reduce effects of lighting, and (ii) the model's superhuman lipreading ability \cite{avhubert}, gained by seeing large amounts of training data of different lighting quality \cite{avhubert,muavic}, which possibly leads to lighting-invariance.
Because \textit{sunny} lighting produces the best WER and research indicates that users strongly prefer daylight-like lighting \cite{Ronft2025-ll} and engage more with synthetic scenes featuring natural illumination \cite{Mahmoudzadeh2021-iv}, this setting is selected for all subsequent experiments.

\subsubsection{Expressiveness}

\begin{table}[htb]
\caption{Average WER (\%) over all SNRs of the fine-tuned models for the expressiveness parameter values.}
\label{table_expressiveness}

\centering
\footnotesize

\setlength{\tabcolsep}{2.5pt} 
\renewcommand{\arraystretch}{1.5}
\begin{tabular}{lccccccccc}
\hline
\textbf{Expressiveness} & 0.00 & 0.25 & 0.50 & 0.75 & 1.00 & 1.25 & 1.50 & 1.75 & 2.00 \\ \hline
\textbf{Avg. WER (\%)}  & 7.92 & 2.91 & 2.31 & 2.90 & 2.84 & 2.29 & 2.82 & 2.12 & 2.55 \\ \hline
\end{tabular}
\end{table}

\raggedbottom

$k=0.00$ (representing a static face) does not provide visual cues, leading to a clear increase in WER at lower SNRs. In contrast, all non-zero settings maintain higher robustness, only showing marginal, non-significant differences (see Table \ref{table_expressiveness}). Although $k = 1.75$ yields the lowest average WER (\SI{2.12}{\percent}), manual inspection revealed that the resulting facial movements appeared unnatural.
In contrast, $k=1.25$ achieved the second-lowest average WER and is found to provide a natural degree of expressiveness, prompting us to proceed with this for subsequent experiments.

\subsubsection{Facial Symmetry}
Although symmetry is often a goal in facial animation, the results show that the original asymmetry achieved superior performance at all SNRs, which is consistent with research identifying asymmetric mouth movement as a characteristic of natural speech \cite{Graves1982-ov, Graves1990-dc, city22692}. Therefore, we proceed with $d=0$.

\subsubsection{Temporal Smoothness}

\begin{table}[htb]
\caption{Average WER (\%) over all SNRs of the fine-tuned models for the smoothness parameter values.}
\label{table_smoothness}

\centering
\footnotesize

\setlength{\tabcolsep}{10pt}
\renewcommand{\arraystretch}{1.5}

\begin{tabular}{lcccc}
\hline
\textbf{Smoothing} & 0.00 & 0.30 & 0.60 & 0.90 \\ \hline
\textbf{Avg. WER (\%)}   & 2.65 & 2.58 & 2.84 & 2.95 \\ \hline
\end{tabular}

\end{table}
\raggedbottom

The smoothness settings of \SI{0.0} and \SI{0.3} yield better WER compared to \SI{0.6} and \SI{0.9} (see Table \ref{table_smoothness}), although the differences are not statistically significant. 
Although heavy smoothing might slightly obscure lip movements, the results indicate that AV-HuBERT is robust to such variations.
Ensuring that the final animations remain free of excessive jitter without sacrificing the rapid transitions necessary for clear speech perception, a smoothing factor of \SI{0.30} is used, which also yields the lowest WER.
Finally, as a result of the intelligibility-focused ablation, the following settings are determined to be the most suitable: \textit{sunny} lighting with the animation post-processing of $k=1.25$ ; $d=0$; $s=0.3$.

\section{Corpus Overview}\label{sec_corpus_overview}
The SyDH corpus comprises two subsets: SyDH-main, the main set, and the ablation subsets. The videos are provided as 3-second MP4 files at $1920 \times 1080$~px and 60~fps including the associated transcript.

\subsection{SyDH}\label{subsec_sydh}
SyDH-main is created using 8 digital humans, accounting for both gender and representational balance of Caucasian and PoC appearances. All available speech data, that is, \SI{1,000} samples per speaker, is selected from GRID speakers \SI{9}, \SI{10}, \SI{11}, \SI{12}, \SI{14}, \SI{15}, \SI{16}, and \SI{18}, resulting in a dataset comprising \SI{8,000}{clips} (\SI{6.67}{hours}).
Speakers 13 and 17 are excluded because their original GRID data contained at least one corrupted clip in which the face was not visible.
When synthesizing the TH videos, the genders of the speakers and avatars are matched. 
SyDH-main is divided into training, validation, and test set, containing \SI{80}{\percent}, \SI{10}{\percent} and \SI{10}{\percent}, respectively, while retaining a uniform distribution over speakers in each split. 

\subsection{Ablation sets} \label{subsec_ablation_sets}
The ablation set pairs four GRID speakers with digital humans. From each speaker, \SI{300} sentences are selected, yielding \SI{1,200} unique audio clips. These same clips are used to generate 16 subsets, each differing only in the parameter configuration under investigation. The ablation sets total \SI{19,200}{clips} (\SI{16}{variants} with \SI{1,200} clips each), comprising \SI{16}{hours} of audiovisual speech.


\section{Quality Assessment}\label{sec_quality_assessments}
The quality of the synthetic talking head videos is assessed via no-reference metrics commonly used for THs \cite{Zhou2024THQA}, applied here to the SyDH-main test set.

\subsection{Image Quality}\label{subsec_img_qual}
To evaluate image quality, one frame per second is sampled and evaluated, and the results are averaged over all frames.
Quantifying the sharpness of our videos, a cumulative probability of blur detection (CPBD) \cite{Narvekar2011CPBD} of \SI{0.537} is reached, surpassing previous TH models \cite{meng2024comprehensivetaxonomyanalysistalking}.
A Natural Image Quality Evaluator (NIQE) index \cite{mittal2013niqe} of \SI{10.77} is achieved, outperforming the methods reported in \cite{Peng2024} for perceived naturalness.

\subsection{Video Quality}\label{subsec_vid_qual}
Video quality models, such as VSFA \cite{li2019vsfa}, SimpleVQA \cite{Wei2022impleVQA}, and Universal Video Quality (UVQ) \cite{Wang2021uvq}, are designed to predict the mean opinion score for videos, thus aligning closer with human perception than purely instrumental image quality metrics.
Particularly SimpleVQA has been demonstrated to highly correlate with the perceived quality of 3D digital humans \cite{Chen2023-bh}.
SyDH-main rated between \enquote{fair} and \enquote{excellent}, scoring a VSFA score of \SI{3.46} out of \SI{5}, a SimpleVQA score of \SI{4.17} out of \SI{5}, and a UVQ score of \SI{4.22} out of \SI{5}.

\subsection{Audiovisual Synchronization} \label{subsec_sync}
To evaluate AV synchronization, we utilize the SyncNet metrics \cite{Peng2024} Lip-Sync Error-Distance (LSE-D) and Lip-Sync Error-Confidence (LSE-C).
The former, LSE-D, measures the feature distance between the audio and video representations. Thus, a lower score indicates tighter temporal alignment.
The latter, LSE-C, measures the confidence in the estimated AV synchronization, with higher scores reflecting greater certainty.
SyDH-main achieves an LSE-C of \SI{4.20} and an LSE-D of \SI{8.96}..
Compared to competing methods, the SyDH pipeline outperforms a majority of TH synthesis approaches presented in \cite{meng2024comprehensivetaxonomyanalysistalking}, showing a high degree of temporal coherence.

\section{Applications}\label{sec_applications}
SyDH provides a foundation for studies of speech understanding with virtual humans, as well as the broader implications of synthetic visual speech for communication and interaction in audiovisual and immersive media.

\subsection{Potential Use Cases} \label{subsec_use_cases}
Well-established AV corpora, such as GRID, serve as resource of human speech for related research. Similarly, SyDH may act as an equivalent resource in the domain of audio-driven digital humans, enabling diverse downstream studies. The corpus supports perception research on multimodal speech recognition, speaker separation, lipreading, and AV gain through augmentation of visual cues.
The ablation set, with its subsets of parameter variations, enables systematic investigations of lighting conditions, expressiveness, symmetry, and smoothing, which are parameters known to influence an avatar's acceptability and naturalness \cite{Wilczkowia2024}. Smoothing in particular is a standard feature in industry tools such as Oculus Lipsync\footnote{\url{https://developers.meta.com/horizon/documentation/unity/audio-ovrlipsync-unity/}(accessed 1. April 2026)}
, Annosoft LipSync\footnote{\url{http://www.annosoft.com/lipsync-tool}(accessed 1. April 2026)}
, and Audio2Face. This allows perceptual studies to validate how these factors shape trust, participation, and perceived emotion of human listeners.
In addition, SyDH can be deployed to study intelligent virtual agents, conversational avatars, or facilitate the perceptual quality assessment of digital humans.
Finally, the use of synthetic digital humans eliminates privacy concerns associated with real faces and enables systematic variation of ethnicity, age, and gender, allowing researchers to study or mitigate appearance-related bias in applications such as customer service and education.


\subsection{Audiovisual Gain} \label{subsec_av_gain}
As a sample application of SyDH, we provide a baseline for assessing AV gain through speech recognition.
For this purpose, we separately fine-tune AV-HuBERT on (a) the training set of SyDH-main, and (b) the corresponding original GRID videos, and then evaluate it with the modalities (i) audio-only, (ii) video-only, and (iii) audiovisual.

To assess whether the observed AV benefit generalizes beyond AV-HuBERT, we repeat the experiment with the pretrained Auto-AVSR model \cite{autoavsr}, which utilizes a different recognition and decoding pipeline.
The preprocessing, hyperparameters, and training strategy follow the AV-HuBERT protocol, while Auto-AVSR's decoding uses a beam search with beam size 10, an attention-only decoding score, zero length penalty, and no external language model. 

Using the test sets of SyDH-main and of the final ablation subset, performance across conditions and training regimes is evaluated using the setup described in Section \ref{subsec_ablation}, thus obtaining WERs for known and unknown speakers.

\begin{figure}[ht]
    \centering
    \includegraphics[trim = 0 11pt 0 0, clip, width=\columnwidth]{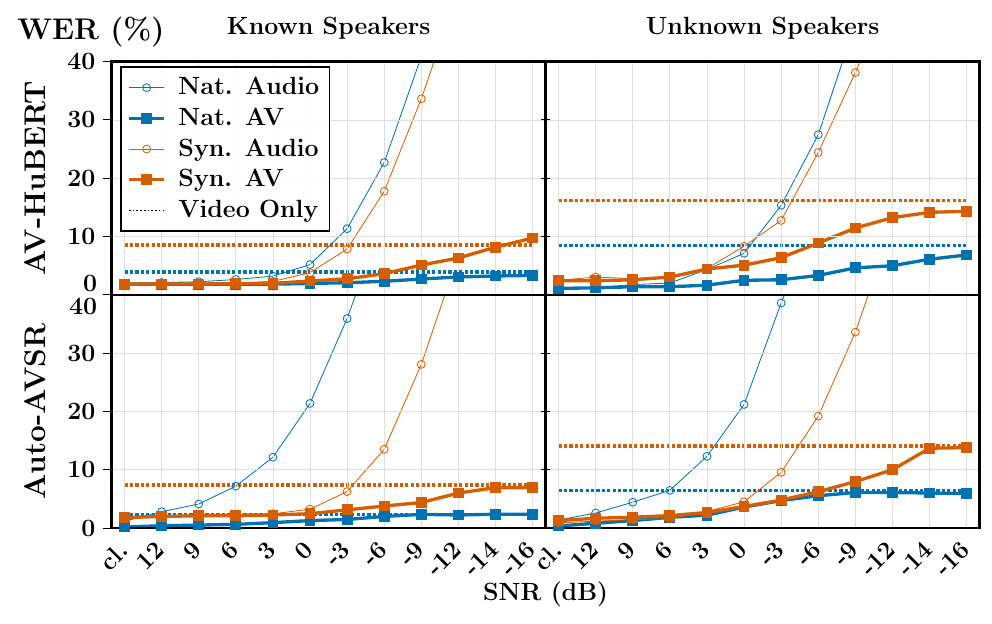}
    \caption{WER across SNRs (including clean) for AV-HuBERT and Auto-AVSR, fine-tuned on SyDH-main (Syn.) and the corresponding natural GRID videos (Nat.), evaluated using test sets of the respective synthetic or natural video modalities on SyDH-main (known) and SyDH-ablation (unknown).}
    \label{fig:sample-applicatipn}
\end{figure}

The results shown in Figure \ref{fig:sample-applicatipn} demonstrate a clear AV gain for both original and digital-human-based THs across AV-HuBERT and Auto-AVSR. While audio-only recognition performance decreases as noise levels increase, AV recognition results converge toward the video-only performance. The models fine-tuned on digital humans exhibit a lower audio-only WER under high noise than the natural baseline. This suggests that the models learned more robust auditory features, likely to compensate for the less informative synthetic visual stimuli. 
By generating visual streams from clean speech while corrupting only the acoustic channel, this setup evaluates how effectively synthetic visual cues support speech recognition under degraded audio conditions. The agreement across two independent AVSR systems indicates that the speech-relevant information contained in the SyDH visual stream is not specific to a single model architecture. Overall, synthetic TH videos, while being slightly less helpful than natural videos, also lead to a clear AV gain in low SNRs, e.g.~improving the WER from \SI{71.69}{\percent} to \SI{14.34}{\percent} with AV-HuBERT, and from \SI{73.89}{\percent} to \SI{13.80}{\percent} with Auto-AVSR, for unknown speakers at \SI{-16}{dB}.

\section{Conclusion}\label{sec_conclusion}
We introduced SyDH, an audiovisual speech corpus of audio-driven digital humans designed to study the role of synthetic talking heads in speech perception. Our pipeline follows an industry-standard production workflow for virtual humans, using digital human created with Character Creator, audio-driven facial animation from Audio2Face, ARKit-based expression representation, and real-time rendering in Unity. The introduced animation parameters further enable control of facial motion, reflecting common practices in animation post-processing. As such, SyDH represents the current generation of digital humans and provides a reproducible and extensible system aligned with practical deployment scenarios.

Quality assessment methods confirm the high quality of SyDH, while our experiments indicate that synthetic THs can provide a strong AV benefit in noisy conditions, suggesting their potential to enhance speech intelligibility. However, our current evaluation relies on two large, pre-trained AVSR systems, AV-Hubert and Auto-AVSR, whose performance is used as a proxy for human intelligibility.
%
%
Although exhibiting human-like audiovisual recognition performance \cite{grasse2025artificialneuralnetworkstrained,Ma2025.08.20.671347}, the model's reliance on large-scale training may overlook human aspects of AV perception. 
Thus, evaluations with human participants are required and will form a central part of our future work. In addition, the exploration of additional animation and environmental factors, and the integration of our TH pipeline into interactive systems, will be other important aspects of future work.

The use of digital humans avoids privacy concerns associated with real faces and enables variation of demographic attributes, supporting ethical and bias-related research.

The SyDH corpus will be publicly released, together with our Unity project under a CC BY-NC 4.0 license.

\bibliographystyle{IEEEtran}

\bibliography{mybib}

@INPROCEEDINGS{Trioux2025SubjectiveFidelityAssessment,
  author={Trioux, Anthony and Gao, Yusong and Song, Jiarun and Wu, Wenjie and Ma, Faming and Yang, Fuzheng},
  booktitle={ICASSP 2025 - 2025 IEEE International Conference on Acoustics, Speech and Signal Processing (ICASSP)}, 
  title={Subjective Fidelity Assessment of Audio- and Video-Driven Talking Head Generation Methods}, 
  year={2025},
  volume={},
  number={},
  pages={1-5},
  doi={10.1109/ICASSP49660.2025.10888660}}

@ARTICLE{Mahmoudzadeh2021-iv,
  title     = "Analyzing occupants' control over lighting systems in office
               settings using immersive virtual environments",
  author    = "Mahmoudzadeh, Parisa and Afacan, Yasemin and Adi, Mohamad Nadim",
  journal   = "Build. Environ.",
  publisher = "Elsevier BV",
  volume    =  196,
  number    =  107823,
  pages     = "107823",
  month     =  jun,
  year      =  2021,
  language  = "en"
}

@ARTICLE{Ronft2025-ll,
  title     = "Human-centric virtual lighting: Effects of color temperature and
               daylight simulation in virtual environments",
  author    = "Ronft, Steffen and Beck, Ann-Kathrin and Lachmann, Thomas",
  journal   = "Appl. Ergon.",
  publisher = "Elsevier BV",
  volume    =  129,
  number    =  104601,
  pages     = "104601",
  month     =  nov,
  year      =  2025,
  copyright = "http://creativecommons.org/licenses/by/4.0/",
  language  = "en"
}

@ARTICLE{Graves1982-ov,
  title     = "Mouth asymmetry during spontaneous speech",
  author    = "Graves, R and Goodglass, H and Landis, T",
  journal   = "Neuropsychologia",
  publisher = "Elsevier BV",
  volume    =  20,
  number    =  4,
  pages     = "371--381",
  year      =  1982,
}

@INPROCEEDINGS{Zhou2024THQA,

  author={Zhou, Yingjie and Zhang, Zicheng and Sun, Wei and Liu, Xiaohong and Min, Xiongkuo and Wang, Zhihua and Zhang, Xiao-Ping and Zhai, Guangtao},

  booktitle={2024 IEEE International Conference on Image Processing (ICIP)}, 

  title={Thqa: A Perceptual Quality Assessment Database for Talking Heads}, 

  year={2024},

  volume={},

  number={},

  pages={15-21},

  doi={10.1109/ICIP51287.2024.10647507}}

@ARTICLE{Graves1990-dc,
  title     = "Asymmetry in mouth opening during different speech tasks",
  author    = "Graves, Roger and Landis, Theodor",
  journal   = "Int. J. Psychol.",
  publisher = "Wiley",
  volume    =  25,
  number    =  2,
  pages     = "179--189",
  month     =  apr,
  year      =  1990,
}

@inproceedings{city22692,
       publisher = {Australasian Speech Science and Technology Association Inc.},
           pages = {2821--2825},
       booktitle = {Proceedings of the 19th International Congress of Phonetic Sciences, Melbourne, Australia 2019},
           month = {August},
            year = {2019},
           title = {Asymmetries in speech articulation as reflected on palatograms: a meta-study},
         address = {Canberra, Australia},
          editor = {S. Calhoun and P. Escudero and M. Tabain and P. Warren},
          author = {Verhoeven, J. and Marien, P. and De Clerck, I. and Daems, L. and Reyes-Aldasoro, C. C. and Miller, N.},
            isbn = {978-0-646-80069-1},
}

@inproceedings{Zhou2024Subjectiveandobjective,
author = {Zhou, Yingjie and Zhang, Zicheng and Sun, Wei and Liu, Xiaohong and Min, Xiongkuo and Zhai, Guangtao},
title = {Subjective and Objective Quality-of-Experience Assessment for 3D Talking Heads},
year = {2024},
isbn = {9798400706868},
publisher = {Association for Computing Machinery},
address = {New York, NY, USA},
url = {https://doi.org/10.1145/3664647.3680964},
doi = {10.1145/3664647.3680964},
booktitle = {Proceedings of the 32nd ACM International Conference on Multimedia},
pages = {6033–6042},
numpages = {10},
location = {Melbourne VIC, Australia},
series = {MM '24}
}

@ARTICLE{Pan2025vasarig,
  author={Pan, Ye and Liu, Chang and Xu, Sicheng and Tan, Shuai and Yang, Jiaolong},
  journal={IEEE Transactions on Visualization and Computer Graphics}, 
  title={VASA-Rig: Audio-Driven 3D Facial Animation with ‘Live’ Mood Dynamics in Virtual Reality}, 
  year={2025},
  volume={31},
  number={5},
  pages={2416-2425},
  doi={10.1109/TVCG.2025.3549168}}

@article{audio2face,
      title={Audio2Face-3D: Audio-driven Realistic Facial Animation For Digital Avatars}, 
      author={Chaeyeon Chung and Ilya Fedorov and Michael Huang and Aleksey Karmanov and Dmitry Korobchenko and Roger Ribera and Yeongho Seol},
      year={2025},
      journal ={arXiv preprint arXiv:2508.16401},
      url={https://arxiv.org/abs/2508.16401}, 
}

@article{quignon2025thevalevaluationframeworktalking,
      title={THEval. Evaluation Framework for Talking Head Video Generation}, 
      author={Nabyl Quignon and Baptiste Chopin and Yaohui Wang and Antitza Dantcheva},
      year={2025},
      journal ={arXiv preprint arXiv2511.04520},
      url={https://arxiv.org/abs/2511.04520}, 
}

@article{meng2024comprehensivetaxonomyanalysistalking,
author = {Meng, Ming and Zhao, Yufei and Zhang, Bo and Zhu, Yonggui and Shi, Weimin and Wen, Maxwell and Fan, Zhaoxin},
title = {A Survey of Talking Head Synthesis Techniques: Portrait Generation, Driving Mechanisms, and Editing},
year = {2026},
issue_date = {May 2026},
publisher = {Association for Computing Machinery},
address = {New York, NY, USA},
volume = {58},
number = {7},
issn = {0360-0300},
url = {https://doi.org/10.1145/3785656},
doi = {10.1145/3785656},
journal = {ACM Comput. Surv.},
month = feb,
articleno = {188},
numpages = {43},
}

@inproceedings{Peng2024,
  author       = {Ziqiao Peng and
                  Wentao Hu and
                  Yue Shi and
                  Xiangyu Zhu and
                  Xiaomei Zhang and
                  Hao Zhao and
                  Jun He and
                  Hongyan Liu and
                  Zhaoxin Fan},
  title        = {SyncTalk: The Devil is in the Synchronization for Talking Head Synthesis},
  booktitle    = {{IEEE/CVF} Conference on Computer Vision and Pattern Recognition,
                  {CVPR} 2024, Seattle, WA, USA, June 16-22, 2024},
  pages        = {666--676},
  publisher    = {{IEEE}},
  year         = {2024},
  doi          = {10.1109/CVPR52733.2024.00070},
}

@ARTICLE{Sumby1954-qr,
  title     = "Visual contribution to speech intelligibility in noise",
  author    = "Sumby, W H and Pollack, Irwin",
  journal   = "J. Acoust. Soc. Am.",
  publisher = "Acoustical Society of America (ASA)",
  volume    =  26,
  number    =  2,
  pages     = "212--215",
  month     =  mar,
  year      =  1954,
  language  = "en"
}

@article{PEELLE2015169,
title = {Prediction and constraint in audiovisual speech perception},
journal = {Cortex},
volume = {68},
pages = {169-181},
year = {2015},
note = {Special issue: Prediction in speech and language processing},
issn = {0010-9452},
doi = {https://doi.org/10.1016/j.cortex.2015.03.006},
url = {https://www.sciencedirect.com/science/article/pii/S0010945215000957},
author = {Jonathan E. Peelle and Mitchell S. Sommers},
}

@Article{Jiang2024Audiodriven,
AUTHOR = {Jiang, Diqiong and Chang, Jian and You, Lihua and Bian, Shaojun and Kosk, Robert and Maguire, Greg},
TITLE = {Audio-Driven Facial Animation with Deep Learning: A Survey},
JOURNAL = {Information},
VOLUME = {15},
YEAR = {2024},
NUMBER = {11},
ARTICLE-NUMBER = {675},
URL = {https://www.mdpi.com/2078-2489/15/11/675},
ISSN = {2078-2489},
DOI = {10.3390/info15110675}
}

@ARTICLE{Devesse2018-as,
  title     = "Speech intelligibility of virtual humans",
  author    = "Devesse, Annelies and Dudek, Alexander and van Wieringen, Astrid
               and Wouters, Jan",
  journal   = "Int. J. Audiol.",
  publisher = "Informa UK Limited",
  volume    =  57,
  number    =  12,
  pages     = "908--916",
  month     =  dec,
  year      =  2018,
  language  = "en"
}

@article{Cooper2025,
author = {John Kyle Cooper and Jonas Vanthornhout and Astrid van Wieringen and Tom Francart},
title ={Objectively Measuring Audiovisual Effects in Noise Using Virtual Human Speakers},

journal = {Trends in Hearing},
volume = {29},
number = {},
pages = {23312165251333528},
year = {2025},
doi = {10.1177/23312165251333528},
}

@misc{Makehuman,
  author={Makehuman},
  title = {Makehuman},
    year = "2026",
  howpublished = {\url{https://github.com/makehumancommunity/makehuman}},
  note = {Accessed: 2026-03-12},
}

@misc{arkit,
  author={Apple},
  year = "2026",
  title = {blendshapes},
  howpublished = {\url{https://developer.apple.com/documentation/arkit/arfaceanchor/blendshapes/}},
  note = {Accessed: 2026-03-13},
}

@misc{VHP,
  author={Geoffrey Gorisse},
    year = "2026",
  title = {Virtual Human Project (VHP)},
  howpublished = {\url{https://github.com/GeoffreyGorisse/VHProject}},
  note = {Accessed: 2026-03-13},
}

@INPROCEEDINGS{Wilczkowia2024,
  author={Wilczkowiak, Marta and Jakubzak, Ken and Clemoes, James and Treptow, Cornelia and Porubanova, Michaela and Read, Kerry and McDuff, Daniel and Kuznetsova, Marina and Rintel, Sean and Gonzalez-Franco, Mar},
  booktitle={2024 IEEE Conference on Virtual Reality and 3D User Interfaces Abstracts and Workshops (VRW)}, 
  title={Ecological Validity and the Evaluation of Avatar Facial Animation Noise}, 
  year={2024},
  volume={},
  number={},
  pages={72-79},
  doi={10.1109/VRW62533.2024.00019}}

@ARTICLE{Cooke2006-bg,
  title     = "An audio-visual corpus for speech perception and automatic
               speech recognition",
  author    = "Cooke, Martin and Barker, Jon and Cunningham, Stuart and Shao,
               Xu",
  journal   = "J. Acoust. Soc. Am.",
  publisher = "Acoustical Society of America (ASA)",
  volume    =  120,
  number    =  5,
  pages     = "2421--2424",
  month     =  nov,
  year      =  2006,
  language  = "en"
}

@article{VARANO2026121654,
title = {Delta-band cortical speech tracking predicts audiovisual speech-in-noise benefit from natural and simplified visual cues},
journal = {NeuroImage},
volume = {325},
pages = {121654},
year = {2026},
issn = {1053-8119},
doi = {https://doi.org/10.1016/j.neuroimage.2025.121654},
url = {https://www.sciencedirect.com/science/article/pii/S1053811925006573},
author = {Enrico Varano and Mike Thornton and Dorothea Kolossa and Steffen Zeiler and Tobias Reichenbach},
}

@inproceedings{avhubert,
  author       = {Bowen Shi and
                  Wei{-}Ning Hsu and
                  Kushal Lakhotia and
                  Abdelrahman Mohamed},
  title        = {Learning Audio-Visual Speech Representation by Masked Multimodal Cluster
                  Prediction},
  booktitle    = {The Tenth International Conference on Learning Representations, {ICLR}
                  2022, Virtual Event, April 25-29, 2022},
  year         = {2022},
}

@INPROCEEDINGS{Bisani2004CI,
  author={Bisani, M. and Ney, H.},
  booktitle={2004 IEEE International Conference on Acoustics, Speech, and Signal Processing}, 
  title={Bootstrap estimates for confidence intervals in ASR performance evaluation}, 
  year={2004},
  volume={1},
  number={},
  pages={I-409},
  doi={10.1109/ICASSP.2004.1326009}}

@misc{Ogun2023,
  author = {Ogun, Sewade},
  title = {ASR Statistical Significance Testing},
  year = {2023},
  publisher = {GitHub},
  journal = {GitHub repository},
  howpublished = {\url{https://github.com/ogunlao/asr_stat_significance}},
}

@inproceedings{muavic,
  author       = {Mohamed Anwar and
                  Bowen Shi and
                  Vedanuj Goswami and
                  Wei{-}Ning Hsu and
                  Juan Pino and
                  Changhan Wang},
  editor       = {Naomi Harte and
                  Julie Carson{-}Berndsen and
                  Gareth Jones},
  title        = {MuAViC: {A} Multilingual Audio-Visual Corpus for Robust Speech Recognition
                  and Robust Speech-to-Text Translation},
  booktitle    = {24th Annual Conference of the International Speech Communication Association,
                  Interspeech 2023, Dublin, Ireland, August 20-24, 2023},
  pages        = {4064--4068},
  publisher    = {{ISCA}},
  year         = {2023},
  url          = {https://doi.org/10.21437/Interspeech.2023-2279},
  doi          = {10.21437/INTERSPEECH.2023-2279},
}

@InProceedings{grasse2025artificialneuralnetworkstrained,
      author={Lukas Grasse and Matthew S. Tata},
title={Artificial Neural Networks Trained on Noisy Speech Exhibit the McGurk Effect}, 
  booktitle    = "arXiv:2411.05715",
      year={2025},
}

@article{Afouras2018LRS3TEDAL,
  title={LRS3-TED: a large-scale dataset for visual speech recognition},
  author={Triantafyllos Afouras and Joon Son Chung and Andrew Zisserman},
  journal={arXiv preprint arXiv:1809.00496},
  year={2018},
  eprint = {1809.00496},
}

@INPROCEEDINGS{autoavsr,
  author={Ma, Pingchuan and Haliassos, Alexandros and Fernandez-Lopez, Adriana and Chen, Honglie and Petridis, Stavros and Pantic, Maja},
  booktitle={ICASSP 2023 - 2023 IEEE International Conference on Acoustics, Speech and Signal Processing (ICASSP)}, 
  title={Auto-AVSR: Audio-Visual Speech Recognition with Automatic Labels}, 
  year={2023},
  volume={},
  number={},
  pages={1-5},
  doi={10.1109/ICASSP49357.2023.10096889}}

@article {Ma2025.08.20.671347,
	author = {Ma, Haotian and Wang, Zhengjia and Zhang, Xiang and Magnotti, John F and Beauchamp, Michael S},
	title = {A Deep Neural Network Model of Audiovisual Speech Recognition Reports the McGurk Effect},
	elocation-id = {2025.08.20.671347},
	year = {2025},
	doi = {10.1101/2025.08.20.671347},
	publisher = {Cold Spring Harbor Laboratory},
	URL = {https://www.biorxiv.org/content/early/2025/10/28/2025.08.20.671347},
	journal = {bioRxiv}
}

@ARTICLE{Yuan2021-db,
  title     = "The impact of temporally coherent visual cues on speech
               perception in complex auditory environments",
  author    = "Yuan, Yi and Lleo, Yasneli and Daniel, Rebecca and White,
               Alexandra and Oh, Yonghee",
  journal   = "Front. Neurosci.",
  publisher = "Frontiers Media SA",
  volume    =  15,
  pages     = "678029",
  month     =  jun,
  year      =  2021,
}

@ARTICLE{Crosse2016-sx,
  title     = "Eye can hear clearly now: Inverse effectiveness in natural
               audiovisual speech processing relies on long-term crossmodal
               temporal integration",
  author    = "Crosse, Michael J and Di Liberto, Giovanni M and Lalor, Edmund C",
  journal   = "J. Neurosci.",
  publisher = "Society for Neuroscience",
  volume    =  36,
  number    =  38,
  pages     = "9888--9895",
  month     =  sep,
  year      =  2016,
}

@ARTICLE{Varano2021-qa,
  title     = "Speech-driven facial animations improve speech-in-noise
               comprehension of humans",
  author    = "Varano, Enrico and Vougioukas, Konstantinos and Ma, Pingchuan
               and Petridis, Stavros and Pantic, Maja and Reichenbach, Tobias",
  journal   = "Front. Neurosci.",
  publisher = "Frontiers Media SA",
  volume    =  15,
  pages     = "781196",
  year      =  2021,
}

@inproceedings{LoshchilovH19,
  author       = {Ilya Loshchilov and
                  Frank Hutter},
  title        = {Decoupled Weight Decay Regularization},
  booktitle    = {7th International Conference on Learning Representations, {ICLR} 2019,
                  New Orleans, LA, USA, May 6-9, 2019},
  publisher    = {OpenReview.net},
  year         = {2019},
  url          = {https://openreview.net/forum?id=Bkg6RiCqY7},
  bibsource    = {dblp computer science bibliography, https://dblp.org}
}

@article{musan2015,
  author = {David Snyder and Guoguo Chen and Daniel Povey},
  title = {{MUSAN}: {A} {M}usic, {S}peech, and {N}oise {C}orpus},
  year = {2015},
  eprint = {1510.08484},
      journal={arXiv preprint arXiv:1510.08484v1}
}

@inproceedings{voca,
    title = {Capture, Learning, and Synthesis of {3D} Speaking Styles},
    author = {Cudeiro, Daniel and Bolkart, Timo and Laidlaw, Cassidy and Ranjan, Anurag and Black, Michael},
    booktitle = {Proceedings IEEE Conf. on Computer Vision and Pattern Recognition (CVPR)},
    pages = {10101--10111},
    year = {2019},
}

@inproceedings{MEAD,
 author = {Wang, Kaisiyuan and Wu, Qianyi and Song, Linsen and Yang, Zhuoqian and Wu, Wayne and Qian, Chen and He, Ran and Qiao, Yu and Loy, Chen Change},
 title = {MEAD: A Large-scale Audio-visual Dataset for Emotional Talking-face Generation},
 booktitle = {ECCV},
 month = aug,
 year = {2020}
}

@INPROCEEDINGS{thqa,
  author={Zhou, Yingjie and Zhang, Zicheng and Sun, Wei and Liu, Xiaohong and Min, Xiongkuo and Wang, Zhihua and Zhang, Xiao-Ping and Zhai, Guangtao},
  booktitle={2024 IEEE International Conference on Image Processing (ICIP)}, 
  title={Thqa: A Perceptual Quality Assessment Database for Talking Heads}, 
  year={2024},
  volume={},
  number={},
  pages={15-21},
  doi={10.1109/ICIP51287.2024.10647507}}

@ARTICLE{Chen2023-bh,
  title     = "A no-reference quality assessment metric for dynamic {3D}
               digital human",
  author    = "Chen, Shi and Zhang, Zicheng and Zhou, Yingjie and Sun, Wei and
               Min, Xiongkuo",
  journal   = "Displays",
  publisher = "Elsevier BV",
  volume    =  80,
  number    =  102540,
  pages     = "102540",
  month     =  dec,
  year      =  2023,
  language  = "en"
}

@ARTICLE{Narvekar2011CPBD,
  author={Narvekar, Niranjan D. and Karam, Lina J.},
  journal={IEEE Transactions on Image Processing}, 
  title={A No-Reference Image Blur Metric Based on the Cumulative Probability of Blur Detection (CPBD)}, 
  year={2011},
  volume={20},
  number={9},
  pages={2678-2683},
  doi={10.1109/TIP.2011.2131660}}

@ARTICLE{mittal2013niqe,
  author={Mittal, Anish and Soundararajan, Rajiv and Bovik, Alan C.},
  journal={IEEE Signal Processing Letters}, 
  title={Making a “Completely Blind” Image Quality Analyzer}, 
  year={2013},
  volume={20},
  number={3},
  pages={209-212},
  doi={10.1109/LSP.2012.2227726}}

@inproceedings{li2019vsfa,
author = {Li, Dingquan and Jiang, Tingting and Jiang, Ming},
title = {Quality Assessment of In-the-Wild Videos},
year = {2019},
isbn = {9781450368896},
publisher = {Association for Computing Machinery},
address = {New York, NY, USA},
url = {https://doi.org/10.1145/3343031.3351028},
doi = {10.1145/3343031.3351028},
booktitle = {Proceedings of the 27th ACM International Conference on Multimedia},
pages = {2351–2359},
numpages = {9},
location = {Nice, France},
series = {MM '19}
}

@inproceedings{Wei2022impleVQA,
author = {Sun, Wei and Min, Xiongkuo and Lu, Wei and Zhai, Guangtao},
title = {A Deep Learning based No-reference Quality Assessment Model for UGC Videos},
year = {2022},
isbn = {9781450392037},
publisher = {Association for Computing Machinery},
address = {New York, NY, USA},
url = {https://doi.org/10.1145/3503161.3548329},
doi = {10.1145/3503161.3548329},
booktitle = {Proceedings of the 30th ACM International Conference on Multimedia},
pages = {856–865},
numpages = {10},
location = {Lisboa, Portugal},
series = {MM '22}
}

@InProceedings{Wang2021uvq,
    author    = {Wang, Yilin and Ke, Junjie and Talebi, Hossein and Yim, Joong Gon and Birkbeck, Neil and Adsumilli, Balu and Milanfar, Peyman and Yang, Feng},
    title     = {Rich Features for Perceptual Quality Assessment of UGC Videos},
    booktitle = {Proceedings of the IEEE/CVF Conference on Computer Vision and Pattern Recognition (CVPR)},
    month     = {June},
    year      = {2021},
    pages     = {13435-13444}
}

@INPROCEEDINGS{ddh-qa,
  author={Zhang, Zicheng and Zhou, Yingjie and Sun, Wei and Lu, Wei and Min, Xiongkuo and Wang, Yu and Zhai, Guangtao},
  booktitle={2023 IEEE International Conference on Multimedia and Expo (ICME)}, 
  title={DDH-QA: A Dynamic Digital Humans Quality Assessment Database}, 
  year={2023},
  volume={},
  number={},
  pages={2519-2524},
  doi={10.1109/ICME55011.2023.00429}}

@inproceedings{amis,
author = {Bhattacharya, Abhinav and Cardoso, Lu\'{\i}s Fernando de Souza and Schleising, Andy and Rendle, Gareth and Kreskowski, Adrian and Immohr, Felix and Rao, Rakesh Rao Ramachandra and Broll, Wolfgang and Raake, Alexander},
title = {AMIS: An Audiovisual Dataset for Multimodal XR Research},
year = {2025},
isbn = {9798400714672},
publisher = {Association for Computing Machinery},
address = {New York, NY, USA},
url = {https://doi.org/10.1145/3712676.3718344},
doi = {10.1145/3712676.3718344},
booktitle = {Proceedings of the 16th ACM Multimedia Systems Conference},
pages = {291–297},
numpages = {7},
location = {Stellenbosch, South Africa},
series = {MMSys '25}
}

@article{barker_2007_grid_si,
title = {Modelling speaker intelligibility in noise},
journal = {Speech Communication},
volume = {49},
number = {5},
pages = {402-417},
year = {2007},
note = {Bridging the Gap between Human and Automatic Speech Recognition},
issn = {0167-6393},
doi = {https://doi.org/10.1016/j.specom.2006.11.003},
url = {https://www.sciencedirect.com/science/article/pii/S0167639306001701},
author = {Jon Barker and Martin Cooke}
}

\end{document}